\documentclass[11pt]{article}
\usepackage[letterpaper,margin=1.12in]{geometry}
\usepackage{amsmath,amsthm,amssymb,booktabs,microtype}
\usepackage{cite}
\usepackage[hidelinks]{hyperref}
\newtheorem{theorem}{Theorem}
\newtheorem{lemma}[theorem]{Lemma}
\newtheorem{proposition}[theorem]{Proposition}
\newtheorem{corollary}[theorem]{Corollary}
\newcommand{\ceil}[1]{\left\lceil #1\right\rceil}
\newcommand{\lgx}{\log_2}
\newcommand{\roots}{\mathcal R}
\newcommand{\kids}{\mathcal C}
\newcommand{\blue}{\mathcal B}
\newcommand{\red}{\mathcal A}

\allowdisplaybreaks
\title{Saving Comparisons with Extra Keys: \\Refuting Frances Yao’s Selection Conjecture}
\author{%
  Jialiang Tang\textsuperscript{1,2}\qquad
  Xiaoming Sun\textsuperscript{1,2}%
  \\[0.6em]
  \small\textsuperscript{1}\,State Key Lab of Processors, Institute of Computing Technology,\\
  \small Chinese Academy of Sciences, Beijing 100190, China\\[0.3em]
  \small\textsuperscript{2}\,School of Computer Science and Technology,\\
  \small University of Chinese Academy of Sciences, Beijing 100049, China%
}
\hypersetup{pdfauthor={Jialiang Tang and Xiaoming Sun}}
\date{}
\begin{document}
\maketitle

\begin{abstract}

Frances Yao conjectured in 1974 that adding extra input keys cannot reduce the optimal worst-case comparison complexity of selecting an element with specified numbers of larger and smaller keys. We disprove this conjecture in the deterministic comparison model. For infinitely many integers $N$,
finding a key with at least two larger and $N-3$ smaller keys among $N+2$
keys requires fewer comparisons than selecting the third largest of $N$
keys. Thus two additional keys suffice. We also obtain counterexamples
for every sufficiently large rank parameter, including families in which
the fraction of additional keys tends to zero.

Our proofs combine a pairing reduction with adversary lower-bound arguments for exact selection. For rank three, the adversary relies on projections to second-largest selection and capacity bounds on partially ordered states. For general ranks, it protects tournament branches to force the algorithm to resolve the relative order of tournament champions. These arguments also yield infinitely many counterexamples to the Kirkpatrick–Aigner formula for third-largest selection, with the number of exceptional input sizes up to $X$ by
$O(X^{2/3}(\log X)^{4/3})$. Finally, for every $k\ge2$ and all
sufficiently large $n$ depending on $k$, we prove
$V_{k+1}(n)\ge n+k\log n-k\log\log k-O(k)$, with an absolute
implied constant.

\end{abstract}

\section{Introduction}

Can additional input keys make a comparison-based selection task easier, while the required order certificate remains fixed? Frances Yao’s selection conjecture formalizes this question for the problem of finding an element with at least $i$ larger and $j$ smaller keys, also known as an $(i,j)$-mediocre element. On a set of \(i+j+1\) keys, such an element must have rank \(i+1\). Adding extra keys expands the set of admissible ranks for the output. The conjecture states that this additional freedom never lowers the optimal worst-case comparison cost~\cite[Chapter 4]{yao}.

We measure the \emph{comparison cost} of deterministic adaptive
algorithms on distinct keys. Each algorithm learns the order through
pairwise comparisons. For integers $n\ge1$ and $1\le t\le n$, denote the minimal worst-case number of comparisons required to select the t-th largest among n keys. For nonnegative integers $i,j$
and an integer $n\ge i+j+1$, let $M_{i,j}(n)$ be the minimum
worst-case number of comparisons needed to return a key with at
least $i$ larger and $j$ smaller keys, or equivalently a key of
descending rank in $[i+1,n-j]$. All logarithms are to base two.

Selecting the $(i+1)$-th largest of any $i+j+1$ of the $n$ keys
satisfies both rank requirements. Thus
$M_{i,j}(n)\le M_{i,j}(i+j+1)=V_{i+1}(i+j+1)$ for all $i,j \ge 0$.
Yao conjectured that this strategy is optimal for all $i,j\ge0$ and $n\ge i+j+1$:
\begin{equation}\label{eq:yao}
 M_{i,j}(n)=V_{i+1}(i+j+1).
\end{equation}

For $i=0$, finding the maximum of any $j+1$ keys takes $j$
comparisons. This is optimal because certifying $j$ smaller keys
requires a chain of comparison results from the output to each of
them, so each of the $j$ keys must lose at least one comparison.
For $i=1$, Yao~\cite[Sec.~4.3, Theorem~5]{yao} proved that
$M_{1,j}(n)=V_2(j+2)=j+\ceil{\log(j+2)}$ for every $j\ge0$ and
$n\ge j+2$. Her adversary records first losses in trees and favors the root
of the larger tree when two undefeated keys are compared. This forces
at least $j$ comparisons among the output
and the keys it is known to exceed, and at least
$\ceil{\log(j+2)}$ additional comparisons involving undefeated keys.
In this paper, we show that the conjecture fails already at $i=2$, and extend our results to exact selection problems.

\subsection{Related work}\label{sec:related}
\subsubsection{Frances Yao's conjecture}
For Frances Yao's conjecture, the case $i=0$ follows from the maximum
tournament on $j+1$ keys, and Yao~\cite[Sec.~4.3, Theorem~5]{yao}
settled $i=1$ with a weighted adversary. Sch\"onhage, Paterson, and
Pippenger~\cite[Theorem~3.1]{spp} showed that the full conjecture
would imply a median-selection algorithm using $2.5n+o(n)$
comparisons. For certain rank requirements, Dumitrescu's
deterministic interval-selection algorithm improves the worst-case
guarantee obtained by applying the best known exact-selection upper
bound to Yao's fixed-subset strategy~\cite[Theorem~1]{dum}. His
randomized algorithm uses $(i+j)+O((i+j)^{3/4})$ comparisons in
expectation for $i,j\ge1$ as $i+j\to\infty$, provided
$n\ge i+j+2(i+j)^{3/4}$~\cite[Theorem~2]{dum}. Dumitrescu
also obtained lower bounds for interval selection by applying
Sch\"onhage's information-theoretic bound for partial-order
production~\cite{schonhage-posets} to the required comparisons
above and below the output~\cite[Sec.~4]{dum}.
D\"orrer et al.~\cite[Sec.~5]{sea} proposed adapting decision-tree
search to find counterexamples to the conjecture. We obtain
counterexamples by proving that an upper bound for interval
selection lies strictly below a lower bound for exact selection.

\subsubsection{Exact selection problem}

\noindent\textbf{Fixed-rank selection.}
For each fixed $t\ge2$, the upper bound of Hadian and Sobel~\cite{hs}
and Kirkpatrick's lower bound~\cite{kirk} give
$V_t(n)=n+(t-1)\log n+O_t(1)$ as $n\to\infty$
(see equations~\eqref{eq:hs} and~\eqref{eq:kirk}). For $t=2$, the
Schreier--Kislitsyn theorem~\cite{kislitsyn} gives the exact value
$V_2(n)=W_2(n)=n-2+\ceil{\log n}$ for $n\ge2$, where $W_t(n)$ is the
minimum worst-case number of comparisons needed to list the top
$t$ keys in order. Floyd gave the exact comparison count for
selecting the second largest from an initial partial
order~\cite[Sec.~5.3.3]{knuth}. Lemma~\ref{lem:second} gives the
formula used in our third-largest lower bound. For $t=3$,
Kirkpatrick's bounds leave a gap of at most one
comparison~\cite{kirk-thesis,third} (see
equations~\eqref{eq:third-upper} and~\eqref{eq:third-lower}).
Aigner~\cite{aigner} independently obtained the upper bound and
claimed it was tight for every $n\ge6$. Eusterbrock~\cite{eu} and
Kirkpatrick~\cite[Sec.~1.3]{third} found the two exceptions
discussed in Section~\ref{sec:further}.
For small inputs, decision-tree search can determine the exact
comparison count for a specified rank. Gasarch, Kelly, and Pugh~\cite{gkp} established values including
$V_4(9)=14$ and $V_5(10)=16$, both tabulated by
Knuth~\cite[Sec.~5.3.3]{knuth}. Oksanen~\cite{oksanen} extended
the search to further cases, and D\"orrer et al.~\cite{sea} obtained
exact counts for all ranks on up to $15$ keys and for several ranks
on $16$ keys.

\noindent\textbf{Selection at general ranks.}
For arbitrary $t$, Blum et al.~\cite{pick} gave an algorithm using
at most $5.4305n$ comparisons in the worst case, and Pratt and
Yao~\cite{prattyao} developed adversary lower bounds.
Kislitsyn's repeated-tournament algorithm gives the upper bound
$W_t(n)\le n-t+\sum_{j=n-t+2}^{n}\ceil{\log j}$ for
$1\le t\le n$~\cite[Sec.~5.3.3]{knuth}. For ranks proportional to
$n$, Dor and Zwick~\cite{dz-alpha} gave an upper bound whose leading
coefficient depends on the binary entropy of the rank fraction.
For the median, Sch\"onhage et al.~\cite{spp} obtained an upper
bound of $3n+o(n)$ comparisons, which Dor and Zwick~\cite{dz-median-upper}
improved to $(2.95+o(1))n$. Bent and John~\cite{bentjohn} proved a
lower bound of $2n-o(n)$, which Dor and Zwick~\cite{dz-median-lower}
raised to $(2+\varepsilon)n$ for an absolute $\varepsilon>0$.
Paterson~\cite{paterson96} surveys this line of work. Under uniformly
random input order, the Floyd--Rivest algorithm~\cite{floydrivest}
selects the $t$-th largest key in $n+\min\{t,n-t\}+o(n)$ expected
comparisons, and Cunto and Munro~\cite{cuntomunro} proved a matching
lower bound up to lower-order terms.

\section{Our results}

\subsection{Disproving Frances Yao's conjecture}

\begin{theorem}[Two extra keys]\label{thm:main}
For every integer $s\ge5$, there exists an integer $m>s$ such that, with
$N=2+(5+2^{1-s})2^m$,
\[
 M_{2,N-3}(N+2)<V_3(N).
\]
In particular, There exists an integer \(k\) with \(6\le k\le64\) satisfying
\[
 M_{2,162\cdot 2^{k-5}-1}(162\cdot 2^{k-5}+4)\le 162\cdot 2^{k-5}+2k+4<V_3(2+162\cdot 2^{k-5}).
\]
\end{theorem}

Theorem~\ref{thm:main} refutes Frances Yao's selection conjecture. 
The first claim shows that two extra keys can lower the optimal worst-case comparison cost for arbitrarily large input instances. The second gives a counterexample whose size is bounded below \(10^{20}\). It guarantees a separating instance within a finite search range; the proof does not explicitly identify a concrete separating parameter.


\begin{theorem}[Large rank requirements]\label{thm:large}
There exists counterexamples to equation (1) for every large $i$. Specifically, both of the statements holds:
\begin{enumerate}
\item[(i)] For every integer $i\ge1024$,
there exists $j\ge2\ceil{i/5}-1$ s.t. $M_{i,j}(2i+j+1)<V_{i+1}(i+j+1)$.
\item[(ii)] For every fixed $0<\alpha<1/40$ and every sufficiently
large integer $i$, there exists $j\ge i^{1+\alpha}$ s.t. $M_{i,j}(2i+j+1)<V_{i+1}(i+j+1)$.
\end{enumerate}
\end{theorem}

Part~(i) shows that for every integer $i\ge1024$, $i$ extra keys
suffice for a counterexample. For a suitable $j$, increasing the
input size from $i+j+1$ to $2i+j+1$ reduces the optimal worst-case
number of comparisons needed to meet the same rank requirements.
Part~(ii) shows that for every sufficiently large integer $i$, there
is a counterexample in which the extra keys make up a vanishing
fraction of the larger input as $i$ grows. For any fixed
$0<\alpha<1/40$, we can take $j\ge i^{1+\alpha}$ once $i$ is
sufficiently large in terms of $\alpha$. The fraction of extra keys
is then $i/(2i+j+1)\le i^{-\alpha}$, which tends to zero
(see Corollary~\ref{cor:extra-fraction}).

\subsection{Further results for exact selection}\label{sec:further}
Based on our disproving techniques, we propose extensive results for several exact selection problems.

For third-largest selection, the previous upper
bound~\cite[Sec.~1.2, equation~(2)]{third} is
\begin{equation}\label{eq:third-upper}
 V_3(n)\le n+1+\ceil{\log\frac{n-1}{4}}+\ceil{\log\frac{n-1}{5}}
 \qquad(\forall n\ge3).
\end{equation}
Kirkpatrick's general lower bound~\cite{kirk}, given in
equation~\eqref{eq:kirk}, yields
\begin{equation}\label{eq:third-lower}
 V_3(n)\ge n+\ceil{\log\frac{n-1}{3}}+\ceil{\log\frac{n-1}{4}}
 \qquad(\forall n\ge5).
\end{equation}
In a block $4p<n-1\le8p$ with $p=2^m$ for $m\ge0$,
the bounds differ by one comparison for $5p+2\le n\le6p+1$
and agree elsewhere in the block. We call equality in
equation~\eqref{eq:third-upper} the Kirkpatrick--Aigner formula.

Eusterbrock~\cite{eu} found the exception $V_3(22)=28$, and
Kirkpatrick~\cite[Sec.~1.3]{third} proved $V_3(42)=50$ and expressed
the belief that $42$ was the last exception. Theorem~\ref{thm:third}(i)
disproves that prediction by giving infinitely many exceptions.

\begin{theorem}[Third-largest selection]\label{thm:third}
For arbitrary integer $m\ge0$ and $p=2^m$, 
\begin{enumerate}
\item[(i)] if $m\ge5$, then for every $r\in\{2,3,4\}$,
\[
 V_3(5p+r)=5p+r+2m+2.
\]
\item[(ii)] if $m$ is sufficiently large, then
\[
 V_3(n)=n+2m+3
 \quad\text{if}\quad
 5p+4096p^{2/3}(m+3)^{4/3}+2\le n\le8p+1.
\]
\end{enumerate}
\end{theorem}

Part~(i) determines the exact number of comparisons at the first
three sizes where the previous bounds differ in each block with
$m\ge5$. At those sizes the formula overestimates the optimum by one
comparison. For sufficiently large $m$, part~(ii) confines all
exceptions in the block to an interval of length
$O(p^{2/3}(m+3)^{4/3})$ just above $5p$. Summing over the blocks
gives $O(X^{2/3}(\log X)^{4/3})$ exceptions among the integers
$3\le n\le X$. Thus the Kirkpatrick--Aigner formula holds for almost
all input sizes
(see Corollary~\ref{cor:third-almost-all}).

Table~\ref{tab:bounds} shows previous bounds and our results for $n\in [4p+2, 8p+1]$ and sufficiently large integer $m$.

\begin{table}[htbp]
\centering\small
\caption{The number of comparisons above $n$, namely $V_3(n)-n$,
within a dyadic block for sufficiently large integers $m$. Here
$p=2^m$ and $b=5p+\lceil4096p^{2/3}(m+3)^{4/3}\rceil+2$.}
\label{tab:bounds}
\begin{tabular}{@{}lll@{}}
\toprule
Input size & Previous bounds & Theorem~\ref{thm:third}\\
\midrule
$4p+2\le n\le5p+1$ & $2m+2$~\cite{third} & $2m+2$\\
$5p+2\le n\le5p+4$ & $\ge2m+2$~\cite{kirk}, $\le2m+3$~\cite{third} & $\boldsymbol{2m+2}$\\
$5p+5\le n<b$ & $\ge2m+2$~\cite{kirk}, $\le2m+3$~\cite{third} & $2m+2$ or $2m+3$\\
$b\le n\le6p+1$ & $\ge2m+2$~\cite{kirk}, $\le2m+3$~\cite{third} & $\boldsymbol{2m+3}$\\
$6p+2\le n\le8p+1$ & $2m+3$~\cite{third} & $2m+3$\\
\bottomrule
\end{tabular}
\end{table}

For fourth-largest selection on $27$ keys, Kirkpatrick's lower
bound in equation~\eqref{eq:kirk} and the Hadian--Sobel upper bound in
equation~\eqref{eq:hs} give $37\le V_4(27)\le38$.
Section~\ref{subsec:fourth-search} gives a reproducible decision-tree
search that starts after $23$
comparisons in four balanced tournaments and finds a continuation
of depth at most $14$. This attains Kirkpatrick's lower bound and
establishes $V_4(27)=37$, closing the one-comparison gap at this
input size.

For general ranks, the Hadian--Sobel upper bound~\cite{hs} and
Kirkpatrick lower bound~\cite{kirk}, as recorded in
\cite[Sec.~5.3.3, equations~(11)--(12)]{knuth}, give for integer
ranks $2\le t\le(n+1)/2$
\begin{align}
 V_t(n)&\le n-t+(t-1)\ceil{\log(n-t+2)},\label{eq:hs}\\
 V_t(n)&\ge n+t-3+\sum_{j=0}^{t-2}
 \ceil{\log\frac{n-t+2}{t+j}}.\label{eq:kirk}
\end{align}
For integers $k\ge2$ and $n\ge2k+1$, Kirkpatrick's lower bound for
$V_{k+1}(n)$ in equation~\eqref{eq:kirk} is
$n+k\log n-k\log k+O(k)$, and the Hadian--Sobel upper bound in
equation~\eqref{eq:hs} is $n+k\log n+O(k)$. For each $k\ge2$ and
all sufficiently large $n$ depending on $k$, we improve the lower bound to $n+k\log n-k\log\log k-O(k)$ in Theorem \ref{thm:rank}.
Other bounds for specific ranks and sizes appear in~\cite{hy,yap,rh}.

\begin{theorem}[A lower bound for general ranks]\label{thm:rank}
There is an absolute constant $C$ such that for every integer $k\ge2$
and every sufficiently large integer $n$ depending on $k$,
\[
 V_{k+1}(n)\ge n+k\log n-k\log\log k-Ck.
\]
\end{theorem}

The gap to the Hadian--Sobel upper bound in equation~\eqref{eq:hs}
is therefore at most $k\log\log k+O(k)$
(see Corollary~\ref{cor:rank-gap}). The same lower bound shows that
returning the top $k+1$ keys in order requires at most
$O(k(1+\log\log k))$ more comparisons than returning them as a set
(see Corollary~\ref{cor:ordered}).

\section{Overview of techniques}
A single pairing pass underlies both separations. An exact rank
among the pair winners certifies the required number of larger keys.
The partners of the selected winner and of all smaller winners add
to the count of smaller keys. Section~\ref{sec:pairing} turns this
observation into a recurrence that the exact comparison counts would
have to satisfy if Yao's equality held at each doubling step.

For third-largest selection, the recurrence doubles $N-2$, where
$N$ is the exact-selection input size at the current scale. At the
starting scale $m\ge5$, a tournament construction meets the budget
of $N+2m+2$ comparisons.
At a later scale an adversary rules out that budget by restricting
attention to orders in which a chosen root is the maximum. Deleting
that root reduces the task to selecting the second largest in the
remaining order. A query involving the chosen root has a fixed
answer under the restriction and leaves one fewer comparison for
the remaining task. The adversary keeps the required number of
remaining comparisons high enough to exclude such queries and
preserves enough weight on the other roots to prevent termination. At the first scale where the budget
fails, pairing and the previous scale's algorithm save a comparison
for the interval problem. Section~\ref{sec:two} proves this
separation.

For higher ranks, we use the partial-order counting method of
Fussenegger and Gabow~\cite{fg} to build $k$ disjoint tournaments
with champions that can occupy the top $k$ positions, where $k\ge2$
is an integer. At scale $2^d$, each champion requires at least $d$
wins for a sufficiently large integer $d$. The adversary then
protects branches of these tournaments so that a decision tree
with a small comparison budget must resolve the champions' order
before certifying rank $k+1$. Resolving that order requires at least
$\lceil\log(k!)\rceil$ additional comparisons. Section~\ref{sec:large}
uses this lower bound to force a failure of the pairing recurrence.

Section~\ref{sec:third} uses the third-largest bounds from
Section~\ref{sec:two} to determine exact values of $V_3(n)$ and
count the exceptions to the Kirkpatrick--Aigner formula.
Section~\ref{subsec:fourth-search} uses a finite decision-tree search
to determine the exact number of comparisons needed to select the
fourth largest of $27$ keys.
Section~\ref{sec:rank}
applies the lower bound from Section~\ref{sec:large} at a scale
chosen for the input size to obtain Theorem~\ref{thm:rank}.

\section{Disproving Frances Yao's conjecture for \texorpdfstring{$i=2$}{i = 2}}\label{sec:two}
Theorem~\ref{thm:main} follows from an upper bound for third-largest
selection at the starting scale and a lower bound at a later scale
of the same pairing recurrence.

\subsection{The pairing reduction}\label{sec:pairing}
We use a pairing step of the kind considered by Dumitrescu~\cite{dum}.
For exact median selection, Dor et al.~\cite{dhuz-pairing} proved
a worst-case lower bound of $2.01n+o(n)$ comparisons for algorithms
that start by comparing $\lfloor n/2\rfloor$ disjoint pairs.
D\"orrer et al.~\cite{sea} showed that the same restriction can
increase the optimal comparison count for exact selection on small
inputs.

\begin{lemma}[Pairing]\label{lem:pair}
Let $k,j$ be nonnegative integers and let $N=k+j+1$. Then
\begin{equation}\label{eq:pair}
 M_{k,2j+1}(2N)\le N+V_{k+1}(N).
\end{equation}
\end{lemma}
\begin{proof}
Compare $N$ disjoint pairs, then select the $(k+1)$-th largest
winner. The $k$ larger winners certify the first rank requirement.
The $j$ smaller winners, their partners, and the selected winner's
own partner are $2j+1$ distinct smaller keys. The number of
comparisons is at most $N+V_{k+1}(N)$.
\end{proof}

Fix a nonnegative integer $k$ and an integer $N_0\ge k+1$. Define
a sequence of exact input sizes by $N_{s+1}=2N_s-k$ for integers
$s\ge0$. At step $s+1$ the relaxed
instance has $N_{s+1}+k=2N_s$ keys and asks for $k$ larger keys
and $N_{s+1}-k-1$ smaller keys. Define the exact-selection overhead
$C_k(n)=V_{k+1}(n)-n+k+1$ for integers $n\ge k+1$. If Yao's
equality holds for the relaxed instance at this step,
equation~\eqref{eq:pair} gives
$V_{k+1}(N_{s+1})\le N_s+V_{k+1}(N_s)$, or equivalently
\begin{equation}\label{eq:pair-recurrence}
 C_k(N_{s+1})\le C_k(N_s)+k.
\end{equation}

\subsection{Partial orders and projection}\label{sec:pre}
Direct each comparison from the larger key to the smaller. All orders
consistent with the answers are precisely the linear extensions of
the resulting partial order. We omit comparisons whose answers are
already determined. Either answer to any remaining comparison is
consistent with some linear extension.

Let $U(x)$ be the set of strict ancestors of $x$ in the transitive
closure. The \emph{roots} $\roots$ are the keys with no ancestors.
Write $r=|\roots|$. For $v\in\roots$ define
\[
 \kids(v)=\{z:U(z)=\{v\}\},\qquad d_v=|\kids(v)|.
\]
We call these keys the children of $v$. For $z\in\kids(v)$ and
$u\in\roots\setminus\{v\}$, respectively, put
\[
 a_z=|\{t:U(t)=\{v,z\}\}|,\qquad
 e_{vu}=|\{t:U(t)=\{v,u\}\}|.
\]
All counts refer to exact ancestor sets. In particular a key with
three or more ancestors contributes to none of them.

If $x$ defeats $y$, the only changes to ancestor sets are the addition
of $U(x)\cup\{x\}$ to $U(y)$ and to the ancestor sets of all strict
descendants of $y$. Also, the earliest and latest possible ranks of
$x$ are $1+|U(x)|$ and the number of keys minus the number of strict
descendants of $x$. These ranks are attained by placing the ancestors
first and $x$ next, or the descendants last and $x$ immediately before
them. Thus a certified exact answer must be comparable to every key.

\begin{lemma}[Weighted tournament]\label{lem:tour}
Let $t\ge1$ be an integer. Given nonnegative integer exponents
$a_1,\ldots,a_t$ with
$\sum_i2^{a_i}\le2^q$ for an integer $q$, there is a knockout
tournament in which player $i$ plays at most $q-a_i$ matches.
\end{lemma}
\begin{proof}
Place consecutive intervals of lengths $2^{a_i-q}$ in $[0,1)$,
in nonincreasing order starting at zero. Each left endpoint is a
multiple of the corresponding length. The intervals therefore give
a binary prefix code with lengths $q-a_i$. Suppress unary vertices
in its tree and play one match at each internal vertex.
\end{proof}

Knuth records the formula for an arbitrary initial partial order
and credits both the formula and its proof to R.~W. Floyd~\cite[Sec.~5.3.3,
Exercise~6 and its solution]{knuth}. Kirkpatrick gives the case of
a disjoint union of stars in~\cite[Sec.~2.1, equation~(3)]{third}.

\begin{lemma}[Second largest]\label{lem:second}
On a partial order with at least two keys, the minimum worst-case
number of additional comparisons needed to select the second largest is
\begin{equation}\label{eq:second}
 r-2+\ceil{\lgx\sum_{v\in\roots}2^{d_v}}.
\end{equation}
\end{lemma}
\begin{proof}
Let $q$ be the ceiling in equation~\eqref{eq:second}. Apply
Lemma~\ref{lem:tour} to the roots with exponents $d_v$.
The champion's original children and the roots it defeated directly
are the only possible runners-up. Indeed every other key has at least
two ancestors. There are at most $q$ candidates, so $r-1$ matches
and at most $q-1$ further comparisons suffice.

For the converse let $b$ be the remaining budget and put
$Q=\sum_v2^{d_v}$. We prove $Q\le2^{b-r+2}$ by induction on the
height of a correct decision tree. At a leaf there is one root with
one child. When two roots meet, let the one with larger $d_v$ win,
breaking ties arbitrarily. The winner gains one child, so $Q$ does
not decrease and $b,r$ both decrease by one. In any other comparison
let a root win if present. The loser is a nonroot, so at most one
child disappears and $Q$ falls by at most a factor of two.
Here only $b$ decreases. In both cases the inductive inequality
on the chosen branch implies the required bound.
\end{proof}

For third-largest selection, a state consists of a partial order on
at least three keys and a budget of $b\ge0$ remaining comparisons.
Call it \emph{solvable} if a correct tree of height at most $b$
exists from that state. Set $c=b-r+3$.
A comparison leaves $c$ unchanged if the loser is a root and
decreases it by one otherwise.

\begin{lemma}[Deletion of a root]\label{lem:projection}
For each root $v$ in a solvable state,
\begin{equation}\label{eq:projection}
 2^{d_v}P_v\le2^c,\qquad
 P_v=\sum_{z\in\kids(v)}2^{a_z}
       +\sum_{u\in\roots\setminus\{v\}}2^{d_u+e_{vu}}.
\end{equation}
If the next comparison involves $v$, the right-hand side can be
replaced by $2^{c-1}$. Conversely, if $v$ is known to be among the
two largest, the inequality with $2^c$ suffices for solvability.
\end{lemma}
\begin{proof}
Restrict to orders with $v$ largest. Every linear extension after
deleting $v$ extends to such an order by prepending $v$. We must
therefore find the second largest of the remaining keys. The
$r-1+d_v$ new roots are the children $z$ of $v$, now with $a_z$
children each, and the other roots $u$, now with $d_u+e_{vu}$
children each. By Lemma~\ref{lem:second}, this requires
$r-3+d_v+\ceil{\lgx P_v}$ comparisons in the worst case. This count
cannot exceed $b$, or $b-1$ if the next query involves $v$, since
that answer is fixed under the restriction. Finally, deleting any guaranteed top-two key makes
the desired answer the second largest of the remaining keys.
\end{proof}

\subsection{An algorithm at \texorpdfstring{$5\cdot2^s+4$}{5 times 2 to the s plus 4}}\label{sec:upper}
\begin{proposition}\label{prop:upper}
For every integer $s\ge5$, setting $N=5\cdot2^s+4$ gives
$V_3(N)\le N+2s+2$.
\end{proposition}
\begin{proof}
For any integer $t\ge0$, a balanced tournament on $2^t$ keys
produces a root with child exponents $0,\ldots,t-1$. When two
children of the same root meet, the loser acquires the winner as its
second ancestor. The winner's
exponent increases by one. Consequently Lemma~\ref{lem:tour} lets us
combine siblings into one child of exponent at most $q$ whenever
their powers $2^{a_z}$ sum to at most $2^q$.

\paragraph{Initial tournaments.}
Form disjoint groups of the following sizes, using the same symbol
for a group and its champion:
\[
 |A|=2^{s+2},\qquad |E|=8,\qquad |D_t|=2^t\quad(2\le t\le s-1).
\]
Their sizes sum to $N$. Run a balanced tournament within each.
With $r$ groups this uses $N-r$ comparisons, leaving $c=2s+5$.
For $0\le t\le s+1$, denote the original child of $A$ of exponent
$t$ by $A_t$.
Reserve $E$ for the final stage.

\paragraph{Challenges by children of $A$.}
Play $A_4$ against $D_2,\ldots,D_{s-1}$ in order until its first loss.
Each victory gives $A_4$ one new key with exactly $A,A_4$ above it.
If it wins throughout, its exponent is $s+2$ and the remaining roots
are $A,E$ (case I).

Otherwise retain the first champion that defeats $A_4$ and play it
against the remaining $D_t$ in order, retaining the winner each time.
Call the survivor $Y$. Write $u=d_Y$ and $f=e_{AY}$. Then
\begin{equation}\label{eq:Y}
 f\in\{0,1\},\qquad u+f=s,\qquad
 \sum_{z\in\kids(Y)}2^{a_z}\le2^s-1 .
\end{equation}
Indeed, just after $D_t$ defeats $A_4$, its child count is $t$,
its shared count with $A$ is one, and its sum is $2^t-1$.
Before the group of height $l$ enters, the incumbent's child count
plus its shared count is $l$, and its sum is at most $2^l-1$.
If it wins, it gains a child of exponent $l$. If the newcomer wins,
the old shared keys gain a third ancestor, and the newcomer has
$l+1$ children and shared count zero. Its new child's exponent is
the incumbent's old child count, at most $l$, since the two
contestants were in disjoint components before this match. This
proves equation~\eqref{eq:Y} by induction.

The roots are now $A,Y,E$, and $c=2s+4$ because only the loss of
$A_4$ decreased $c$. Compare $A_{s+1}$ with $Y$. If $A_{s+1}$ wins,
its exponent increases to $s+2$ (case II). Otherwise $d_A=s$,
$e_{AY}=f+1$, and $c=2s+3$. Compare $A$ with $Y$.
If $A$ wins (case III), the new child $Y$ has exponent
$u+f+1=s+1$. If $Y$ wins (case IV), the new child $A$ has
exponent $s+1+f$. Here and below $f$ retains its value
from equation~\eqref{eq:Y}.

\paragraph{Reduction to two roots.}
Write $X,E$ for the remaining roots and $q=c-d_X$. In cases I--III
combine the four children of $A$ of exponents $0,1,2,3$ into one
of exponent at most $4$. In case IV combine the $u$ original
children of $Y$ into one of exponent at most $s$ by equation~\eqref{eq:Y}.
Every such match reduces $c$ and $d_X$ together. Table~\ref{tab:cases}
records the resulting bounds. For example, in case IV we have
$q=2s+3-(u+1)=s+2+f$ before combining.

\begin{table}[htbp]
\centering
\caption{Children of $X$ in order of play against $E$. Each list gives
upper bounds on the exponents. The last column counts the children.}
\label{tab:cases}
\begin{tabular}{@{}ccccc@{}}
\toprule
Case & $X$ & $q$ & Exponent bounds & $t$\\
\midrule
I & $A$ & $s+3$ & $4,5,\ldots,s+2$ & $s-1$\\
II & $A$ & $s+3$ & $4,5,\ldots,s,\ s+2$ & $s-2$\\
III & $A$ & $s+2$ & $4,5,\ldots,s+1$ & $s-2$\\
IV & $Y$ & $s+2+f$ & $s,\ s+1+f$ & $2$\\
\bottomrule
\end{tabular}
\end{table}

\paragraph{Final challenges.}
Play the listed children against $E$ until one wins or the list is
exhausted. Every victory by $E$ preserves $q$ and gives the losing
child exactly the two ancestors $X,E$.

If a child wins, $X$ becomes the unique root, hence the maximum.
The winner gains one in its exponent, and the earlier losers to
$E$ now have at least three ancestors. If the winning child's listed
bound was $l$, strict increase of the bounds gives
\[
 P_X\le 2^{l+1}+\sum_{j=l+1}^{q-1}2^j=2^q.
\]
Lemma~\ref{lem:projection} completes the selection within budget.

If $E$ wins throughout, $d_X=0$. Every key other than $X,E$ lies
below $E$, since a maximal exception would have only $X$ above it
and would be a child of $X$. Hence $E$ is among the top two.
We have $c=q$, $d_E=3$, and $e_{EX}=t$. The original children of
$E$ still have exponents $0,1,2$. The sufficient condition for
deleting $E$ is therefore $7+2^t\le2^{q-3}$. In the four rows
the differences $2^{q-3}-2^t$ are respectively
$2^{s-1},3\cdot2^{s-2},2^{s-2},2^{s-1+f}-4$, all at least seven.
\end{proof}

\subsection{A weight bound for solvable states}\label{sec:weight}
The projection inequality controls each possible maximum separately.
For the adversary we need a quantity that also behaves well when
two candidates for the maximum are compared.

For a root $v$, start with $t=1$ and process the numbers $x=2^{a_z}$
for $z\in\kids(v)$ in any order, replacing $t$ by
$F_x(t)=t+\min\{t,x\}$ at each step.
Let $w_v$ be the maximum final value over the orders, and put
$W=\sum_{v\in\roots}w_v$. Each step at most doubles $t$ and adds
at most $x$. Thus
\begin{equation}\label{eq:weight}
 1\le w_v\le\min\Big\{2^{d_v},1+\sum_{z\in\kids(v)}2^{a_z}\Big\},
 \qquad 2^{d_v}(W-1)\le2^c
\end{equation}
in every solvable state, since $P_v\ge W-1$.

\begin{lemma}\label{lem:move}
If two roots $v,u$ meet and $v$ wins, then
$w'_v\ge w_v+\min\{w_v,w_u\}$, and other surviving roots retain
their weights. If a nonroot loses, at most one root's weight changes,
and it retains at least half its former value.
\end{lemma}
\begin{proof}
After the root comparison, $u$ becomes a child of exponent
$d_u+e_{vu}$, and the old children of $v$ retain their exponents.
Append $u$ to an optimal order for $v$. Its power is at least $w_u$,
which gives the first assertion.

A losing child disappears from its parent's list. Every descendant
of that child with exactly two old ancestors contributed only to the
departing child's exponent. A loser with two ancestors can decrease
at most one child exponent by one, since all its descendants already
have at least three ancestors. A loser with more ancestors affects
no list. Thus at most one list loses an entry or has one power
halved. Follow the former maximizing order, skipping a deleted
entry. At the affected step the new running value is at least half
the old one. Monotonicity and $F_x(t/2)\ge F_x(t)/2$ propagate
the bound through the remaining steps.
\end{proof}

\begin{lemma}\label{lem:capacity}
Every solvable state satisfies $W\le B(c)$, where $B(0)=B(1)=3$ and
for integers $k\ge1$,
\[
 B(2k)=1+2^k,\qquad B(2k+1)=1+3\cdot2^{k-1}.
\]
\end{lemma}
\begin{proof}
At a successful leaf the two ancestors of the output are either
incomparable roots with no children or a root and its unique child.
Every other key except the output lies below it. Thus $W=2$.
Since each comparison eliminates at most one root, $b\ge r-2$
and $c\ge1$ in any solvable state.

Suppose $W>B(c)$. Equation~\eqref{eq:weight} rules out $c=1$.
We show that some answer preserves the strict violation, contradicting
finiteness of a correct tree. When two roots meet, choose the one
of greater weight, breaking ties arbitrarily. Lemma~\ref{lem:move}
keeps $W$ from decreasing and $c$ stays fixed.

Otherwise let a root win if present. Then $c$ decreases by one.
By Lemma~\ref{lem:move} the loss is at most $2^{d_v-1}$ for the
affected root $v$. If $c=2k$, the strict violation and
equation~\eqref{eq:weight} give $d_v\le k-1$. If $c=2k+1$, they give
$d_v\le k$. For $c\ge3$ the respective loss bounds $2^{k-2}$
and $2^{k-1}$ equal $B(c)-B(c-1)$. For $c=2$ every root has
degree zero, so the loss is zero. The violation persists in all cases.
\end{proof}

\subsection{A lower bound above \texorpdfstring{$5\cdot2^m$}{5 times 2 to the m}}\label{sec:lower}
We next prove a lower bound at input sizes just above a fixed
multiple of a power of two. The parameters in the statement allow
both an explicit finite application and an asymptotic one.

\begin{proposition}\label{prop:lower}
Let $m\ge5$ be an integer, $p=2^m$, and $0<\delta\le1/16$.
Suppose there exist an integer $1\le H\le m$ and a real $L>0$
satisfying
\begin{align}
 4L(m+2)(m+3)&<\delta p/8,\qquad L<\delta p/12,
 \label{eq:small}\\
 (3\delta/4)2^H&>8,\label{eq:growth}\\
 L2^{-h}&>B(m+4-h)\qquad (h=0,\ldots,H).\label{eq:gap}
\end{align}
Then every integer $N\ge(5+\delta)p+2$ satisfies
$V_3(N)>N+2m+2$.
\end{proposition}

Assume to the contrary that a tree with this budget exists.
Every state that we reach must be solvable with the remaining
budget. Our adversary first forces the formation of a root $A$
with many children. It then keeps the number of comparisons needed
to select the second largest after deleting $A$ high enough to
exclude any query involving $A$. This constraint must be renewed
after every answer. We will also retain enough weight outside $A$
to rule out a successful leaf.
All ties in the adversary's choices may be resolved arbitrarily.

\subsubsection*{Forcing a candidate maximum}
Initially $c=2m+5$ and $W=N$. Until some root has $m+2$ children,
let the root with larger $w_v$ win each comparison of two roots.
By Lemma~\ref{lem:move} these answers keep $W\ge N$.
No other comparison can occur during this phase. Indeed, by letting
a nonroot lose, the adversary would decrease $c$ by one while losing
at most $2^{m+1}/2=p$ in weight. The resulting state would satisfy
\[
 W'\ge N-p>4p+1=B(2m+4),
\]
contradicting Lemma~\ref{lem:capacity}. The phase cannot end at a
leaf since $W>2$. Each match increases the winner's child count by
one, so a root $A$ with exactly $m+2$ children must appear.
All matches so far merged separate components. In particular, each
child of $A$ had at most $m+1$ children when it lost to $A$, and
its exponent has since remained unchanged.

\subsubsection*{The projected order after deleting \texorpdfstring{$A$}{A}}
Call the members of $\red=\kids(A)$ \emph{red} and those of
$\blue=\roots\setminus\{A\}$ \emph{blue}. These are precisely
the roots after deleting $A$, which we call the projected roots.
Set
\[
 d=d_A,\qquad h=m+3-(c-d).
\]
Initially $h=0$. In comparisons between projected roots a red loss
decreases both $c$ and $d$ by one, whereas a blue loss changes
neither. Thus $h$ stays fixed. For other queries avoiding $A$,
we will choose a loser outside the projected roots, increasing $h$
by one. We call the latter step a normalization step.

For red $z$ and blue $v$ define
\[
 x_z=2^{h+a_z},\qquad y_v^*=2^{h+d_v+e_{Av}},\qquad
 y_v=\begin{cases}
 2^hw_v&\text{if }2^hw_v<L,\\
 y_v^*&\text{otherwise}.
 \end{cases}
\]
In the first case $v$ is \emph{small}, in the second \emph{large}.
The distinction lets us use the additive weight guarantee of
Lemma~\ref{lem:move} for small roots and the powers of two in
the projection inequality for large ones. Write
\[
 R=\sum_{z\in\red}x_z,\qquad Y=\sum_{v\in\blue}y_v,\qquad
 S=\sum_{v\in\blue}w_v .
\]
Since $y_v\le y_v^*$, Lemma~\ref{lem:projection} gives
\begin{equation}\label{eq:cap}
 R+Y\le R+\sum_{v\in\blue}y_v^*=2^hP_A\le 2^{h+c-d}=8p .
\end{equation}
If the next comparison involves $A$, the same lemma gives
$2^hP_A\le4p$. Thus $R+Y>4p$ excludes such a comparison at the
current state.

\begin{lemma}\label{lem:normalize}
For a query avoiding $A$ that is not between two projected roots,
there is an answer that preserves both color classes and increases
$h$ by one. Every term in $R+Y$ at least doubles except possibly
one, which does not decrease. If a red exponent decreases, it
decreases by one and all blue weights $w_v$ stay fixed.
\end{lemma}
\begin{proof}
If either key has at least two ancestors, let such a key lose.
Otherwise let a child of a blue root lose. Such a child exists
because the comparison is not between projected roots. The loser
is a nonroot and is not red. Thus $c$ drops by one and $d$ stays fixed.

Only the loser and its descendants can gain ancestors. If the loser
has more than two ancestors, no relevant count changes. With exactly
two, it can decrease just one red exponent, one blue child exponent,
or one shared count by one, or affect none of these. Its descendants
already have at least three ancestors. If a child of a blue root
loses, its disappearance and the loss of the contributions of its
descendants with two ancestors affect just the list of that blue root.

Before multiplying by the new $2^h$, any affected red power retains
half its value. For an affected blue root, both $w_v$ and
$2^{d_v+e_{Av}}$ retain at least half, by Lemma~\ref{lem:move}
and the count changes just described. After multiplication, a large
root therefore remains large, and a small root that becomes large
receives at least its new $2^hw_v$. This proves all assertions.
\end{proof}

\subsubsection*{Maintaining the adversary invariants}
We first describe the strategy up to the appearance of a red term
equal to $4p$. Initially all red terms are at most $2p$.
Let $E$ be $4L$ times the number of wins by a red root against
a small blue root since $A$ was chosen. Introduce
\[
 D_1=R+Y-4p,\qquad D_2=R+2Y-6p,\qquad D_4=R+4Y-8p.
\]
The first quantity excludes queries involving $A$. The last forces
blue weight to remain. The middle one controls the number of
normalization steps and resolves a choice between two possible
answers. The coefficients $1,2,4$ reflect the only ambiguous
ratio in a comparison of two powers of two: when $x=2y$, moving
from $(R,Y)$ to $(R\pm x,Y\mp y)$ leaves $R+2Y$ invariant. Define
\[
 e=E/p,\qquad F=(R+2Y+E)/p,\qquad \beta=\delta p/2-E.
\]
Call a state ordinary if no red term has yet reached $4p$.
At ordinary states on the chosen path we maintain
\begin{align}
 D_1,D_4&\ge\beta,\qquad D_2+E\ge2\delta p,\label{eq:margins}\\
 0\le h&\le H,\qquad
 F\ge8+\delta/8+(3\delta/4)2^{h-1}\quad\text{if }h\ge1.
 \label{eq:ind}
\end{align}
At initialization $E=h=0$. We have $R\ge w_A-1$,
$Y\ge N-w_A$, and $w_A\le 4p$. Hence $D_1\ge(1+\delta)p+1$,
$D_2\ge2\delta p+3$, and $D_4\ge4\delta p+7$.

\paragraph{Accounting for small blue roots.}
Along the strategy below, no red root is introduced, surviving red
terms never decrease, and a win against a small blue root doubles
the winning red term. Indeed, a defeated blue root then has exactly
$A$ and its red opponent above it. Other red victories also double
the winner's term, and Lemma~\ref{lem:normalize} handles normalization
steps. Each red term starts at least one and is bounded by $8p$
by equation~\eqref{eq:cap}. Thus on every prefix, including a step entering
the final phase,
\begin{equation}\label{eq:E}
 E\le4L(m+2)(m+3)<\delta p/8.
\end{equation}
This count uses only the answers already given and the necessary
condition in equation~\eqref{eq:cap} at the resulting state. In the next three
lemmas we assume that all preceding answers follow the strategy,
so that equation~\eqref{eq:E} holds at the current state. We use the bound
at a successor only after specifying the answer.

\begin{lemma}\label{lem:old}
At any ordinary state satisfying equations~\eqref{eq:margins}--\eqref{eq:ind},
the next query avoids $A$, and
\[
 Y>\delta p/12,\qquad S\ge L2^{-h},\qquad d\ge2.
\]
In particular the state is not a leaf and every $x_z,y_v^*$ is at most
$4p$.
\end{lemma}
\begin{proof}
We have $D_1\ge\beta>0$. Also $3Y\ge D_4\ge\beta>\delta p/4$
by equations~\eqref{eq:cap} and~\eqref{eq:E}. Hence $Y>L$.
One large blue root suffices to give $S\ge L2^{-h}$. If all are
small, $S=Y2^{-h}$. This lower bound exceeds $B(m+4-h)$
by equation~\eqref{eq:gap}, excluding a leaf. If $d\le1$, then
$c=m+3-h+d\le m+4-h$. Monotonicity of $B$ and
Lemma~\ref{lem:capacity} would give $W<S$. Thus at least two
red roots and one blue root are present. The full terms are powers
of two with sum at most $8p$, so none can exceed $4p$.
\end{proof}

\begin{lemma}\label{lem:colors}
For any query between projected roots at an ordinary state satisfying
the invariants, the adversary can keep $F$ from decreasing and
preserve the inequalities in equation~\eqref{eq:margins}, with one possible exception. In that
exception a red term becomes $4p$ and the new blue sum exceeds $L$.
\end{lemma}
\begin{proof}
Throughout this proof $h$ is unchanged. When two projected roots
meet, the loser disappears from the projected roots and the winner
gains one child in the projected order. Thus its full term doubles.
The other full terms are unchanged.

For two red roots let the larger term win. For two small blue roots
let the larger $w_v$ win. Lemma~\ref{lem:move} ensures that their
combined contribution does not decrease even if the winner becomes
large. If at least one of two blue roots is large, choose the larger
$y_v$. It is large, remains large, and doubles its full term.
These choices decrease neither $R$ nor $Y$.

Consider a red term $x$ and a blue term $y$. A red victory changes
$(R,Y)$ by $(x,-y)$. If the blue root is small, choose this answer.
The increase $4L$ in $E$ covers every loss in the three inequalities
since $y<L$. A large blue victory changes $(R,Y)$ by $(-x,y)$:
the defeated red root increases $e_{Av}$ by one and the blue
winner's original children are unaffected. Against a large blue
root choose red if $x\ge4y$ and blue if $x\le y$. All three
$D_i$ are then nondecreasing.

Both $x$ and a large blue $y$ are powers of two, so only $x=2y$
remains. Either answer preserves $D_2$ and $F$.
If $y\le p/2$, choosing red decreases $D_4$ by $2y$ and increases
$D_1$, whereas choosing blue decreases $D_1$ by $y$ and increases
$D_4$. Failure of both choices would imply
$D_4+2D_1<3\beta+4y$. But
\[
 D_4+2D_1=3D_2+2p>3\beta+4y,
\]
where we used $D_2\ge2\delta p-E>\beta$.

If $y>p/2$, then $x<4p$ forces $x=2p$ and $y=p$.
Choose blue when $D_1\ge p+\beta$. Otherwise choose red.
This is the exceptional transition. The new red term is $4p$ and
the remaining blue sum is
\[
 Y-p=D_2-D_1+p>3\delta p/2>L .
\]
No lower bound on the new $D_4$ is needed in this case.
\end{proof}

\begin{lemma}\label{lem:step}
At an ordinary state satisfying equations~\eqref{eq:margins}--\eqref{eq:ind},
the answer of Lemma~\ref{lem:normalize} preserves both sets of
inequalities, including $h'\le H$.
\end{lemma}
\begin{proof}
Primes denote the new state. Since $R,Y$ do not decrease and
$E'=E$, the margins persist. To control $h'=h+1$, let $a$ denote
the old contribution of the exceptional term of
Lemma~\ref{lem:normalize} to $(R+2Y)/p$, or zero if all terms
at least double. Thus $a=x_z/p$ for red and $a=2y_v/p$ for blue.
We have
\begin{equation}\label{eq:F}
 F'\ge 2F-e-a,\qquad F'\le16+e.
\end{equation}
The second inequality follows from equation~\eqref{eq:cap}.
By Lemma~\ref{lem:old} applied to the \emph{old} state, either
$a\le4$ or $a=8$. Indeed, small blue terms are below $L<p$,
and a large blue term exceeding $2p$ must equal $4p$.

For $h=0$ and $a\le4$, use $F\ge6+2\delta$ to obtain
$F'\ge8+4\delta-e$. For $h=0$ and $a=8$ we have $Y\ge4p$, so
\[
 F=(R+Y)/p+Y/p+e\ge8+\delta/2
\]
by the $D_1$ margin. This gives $F'\ge8+\delta-e$.
Both estimates imply $F'>8+7\delta/8$, as needed at $h'=1$.
For $h\ge1$, use $a\le8$ and $e<\delta/8$ to get
\[
 F'-8\ge2(F-8)-e
 >\delta/8+(3\delta/4)2^h.
\]
In either case an increase to $h'=H+1$ would force
$F'>16+\delta/8$ by equation~\eqref{eq:growth}, contradicting
equation~\eqref{eq:F}.
This establishes the induction without assuming any bound on the
new $h$ in advance.
\end{proof}

\subsubsection*{Preserving a red term of size \texorpdfstring{$4p$}{4p}}
\begin{proof}[Completion of the proof of Proposition~\ref{prop:lower}]
Lemmas~\ref{lem:old}--\ref{lem:step} apply inductively from the
initial state after $A$ is chosen. As long as all red terms are
below $4p$, they exclude termination and give an answer to every
possible query. The tree is finite, and each surviving red term
either stays fixed or doubles. Consequently some red term must
first reach $4p$ exactly.

Call its root $z$ and let $h_*$ be the value of $h$ upon entry.
Then $h_*\le H$ and $Y>L$, by the margins and equation~\eqref{eq:cap}
or by the exceptional case of Lemma~\ref{lem:colors}. As in
Lemma~\ref{lem:old}, we have
\[
 S\ge L2^{-h_*}>B(m+4-h_*).
\]
From now on we preserve $x_z=4p$, this bound on $S$, and
$h\ge h_*$. The presence of a blue root makes $R+Y>4p$, excluding
a query involving $A$. Also $d\ge2$, since otherwise
$c\le m+4-h_*$ would contradict Lemma~\ref{lem:capacity}.

If $z$ meets another projected root, let $z$ win. Its term doubles to
$8p$ while at least one further projected root survives, violating
equation~\eqref{eq:cap}. Such a query is impossible in a correct tree.
For two blue roots choose the one of greater weight $w_v$ to
preserve $S$. Let blue defeat any red root other than $z$.
This changes a shared count but leaves the winner's weight unchanged.
Between two other red roots choose either answer. These moves
leave $h$ and $x_z$ fixed.

For every remaining query apply Lemma~\ref{lem:normalize}.
If $a_z$ is unchanged, then $x_z$ becomes $8p$ with a blue root
still present, again violating equation~\eqref{eq:cap}. Otherwise the decrease
of $a_z$ by one cancels the increase in $h$, and all blue weights
remain fixed. Hence the three conditions persist. Since $W\ge S>2$
excludes every successful leaf, this contradicts finiteness of the
tree.
\end{proof}

\subsection{Counterexamples with two extra keys}\label{sec:end}
\begin{proof}[Proof of Theorem~\ref{thm:main}]
Fix an integer $s\ge5$, set $\delta=2^{1-s}$, and define
\[
 N_t=2+(5+\delta)2^t,\qquad T_t=N_t+2t+2\qquad(t\ge s).
\]
The $N_t$ are integers satisfying $N_{t+1}=2N_t-2$, and
$N_s=5\cdot2^s+4$. Proposition~\ref{prop:upper} gives
$V_3(N_s)\le T_s$. If the bound fails at a later scale, let $k$
be the first index for which $V_3(N_k)>T_k$. Applying
Lemma~\ref{lem:pair} at $N_{k-1}$ gives
\[
 M_{2,N_k-3}(N_k+2)
 \le N_{k-1}+V_3(N_{k-1})
 \le N_{k-1}+T_{k-1}
 =T_k<V_3(N_k).
\]

To force such a failure, fix a positive integer $H$ satisfying
equation~\eqref{eq:growth}. For a sufficiently large integer
$m\ge\max\{5,H,s+1\}$, take $p=2^m$ and
$L=2^{3m/4}$. The inequalities in equation~\eqref{eq:small} follow from
$(m+2)(m+3)2^{-m/4}\to0$. For every $0\le h\le H$,
\[
 L2^{-h}\ge2^{3m/4-H}>1+2^{\ceil{(m+4)/2}}\ge B(m+4-h),
\]
so equation~\eqref{eq:gap} also holds. Proposition~\ref{prop:lower} gives
$V_3(N_m)>T_m$. The first failure therefore occurs at an index
strictly larger than $s$, proving the first assertion.

For the finite range, set $s=5$, so that $N_t=2+162\cdot 2^{t-5}$
and $\delta=1/16$. Take
\[
 m=64,\qquad p=2^{64},\qquad H=8,\qquad L=2^{42}.
\]
The two inequalities in equation~\eqref{eq:small} follow from
$128\cdot4\cdot66\cdot67<2^{22}$ and $192<2^{22}$, respectively.
The left side of equation~\eqref{eq:growth} is $12$. For $0\le h\le8$,
\[
 B(68-h)\le1+2^{\ceil{(68-h)/2}}<2^{42-h},
\]
since $42-h-\ceil{(68-h)/2}\ge4$. This verifies equation~\eqref{eq:gap}.
Proposition~\ref{prop:lower} forces a failure by $t=64$, so the
pairing argument gives a counterexample at some $6\le k\le64$.
\end{proof}

\section{Disproving Frances Yao's conjecture for large ranks}\label{sec:large}
If Yao's equality holds at each step, the pairing
recurrence in equation~\eqref{eq:pair-recurrence} allows the exact-selection
overhead $C_k(n)$ to increase by at most $k$ per step. For both
regimes of Theorem~\ref{thm:large}, a lower bound on $V_{k+1}(n)$
eventually exceeds the budget permitted by this recurrence.

\subsection{A lower bound at scale \texorpdfstring{$2^d$}{2 to the d}}\label{sec:general}
\begin{proposition}\label{prop:budget}
Fix integers $k\ge2$ and $0\le S<\log(k!)$. For all sufficiently
large integers $d$ and every integer $n\ge(2k+S/2+1)2^d$,
\[
 V_{k+1}(n)>n-k-1+kd+S.
\]
\end{proposition}

Assume there is a correct tree of depth at most $n-k-1+D$, where
$D=kd+S$. Put $p=2^d$. We use only actual comparisons when counting
wins and losses. Reachability determines which comparisons are legal.
A set is \emph{upper} if it contains every ancestor of each member.
Every such set can be placed first in a linear extension.

\subsubsection*{Accounting for comparisons}
After $a$ comparisons let $P$ be the current order. For any upper
set $J$ of size $h\le k$, let $Q=P-J$, $q=k-h$, and write $r(Q)$
for its number of roots. Define
\[
 E(J)=a-(n-h-r(Q)).
\]
Thus each key losing in $Q$ accounts for one free comparison.
All comparisons incident to $J$ and all losses after the first
within $Q$ count toward $E(J)$. No path between remaining keys
can pass through $J$.

\begin{lemma}\label{lem:count}
Assign weights $0<w_v\le2^{a_v}$ to any subset of the roots of $Q$,
where $a_v$ counts keys whose only ancestor in $Q$ is $v$.
Let $e_q$ be the sum of products of weights over all $q$-subsets
of these roots, with $e_0=1$. If $e_q>0$, then
\[
 E(J)+\log e_q\le D .
\]
In particular $E(J)\le D$ for every upper set of size $k$.
\end{lemma}
\begin{proof}
Fix the first $h$ positions to a linear extension of $J$. The residual
task is selection of rank $q+1$ in $Q$. Following~\cite{fg}, use
$\Phi(Q)=\sum_I 2^{r(Q-I)}$ over upper sets $I$ of size $q$.
For a comparison crossing $I$, its term survives unchanged in one
branch. Otherwise it survives in both, each time losing at most a
factor of two, since adding an edge removes at most one root.
At a successful leaf the output is comparable to every other key:
its earliest and latest possible positions coincide. Thus $I$ is
unique and its deletion leaves one root. The leaf potential is two,
so the remaining depth is at least $\log\Phi(Q)-1$.
Choosing $q$ roots for $I$ exposes at least $\sum_{v\in I}a_v$
additional roots. Hence $\Phi(Q)\ge2^{r(Q)-q}e_q$.
Adding $a$ and using the depth bound proves the claim.
\end{proof}

\subsubsection*{Building the champions}
Maintain active rooted trees, initially singletons, and an initially
empty set $H$ of champions. A key outside the active trees and $H$
is retired but can still be queried. In an active tree the strict
ancestors of a key are exactly its predecessors on the path from
the root. Answer incomparable queries as follows.
\begin{enumerate}
\item A champion beats every nonchampion. Between champions retain
the answer consistent with at least half the linear extensions of
the order restricted to $H$.
\item When two active roots meet, the larger tree wins, with ties
arbitrary. Attach the losing root as a child. If the merged size
exceeds $p/2$, record the tree permanently, add its root to $H$,
and retire the other members. Its size is at most $p$.
\item Otherwise an active key beats a retired key, and an active
root beats an active nonroot. Resolve remaining ties arbitrarily.
Whenever an active key loses outside the merger rule, including
to a champion, discard its entire active tree by retiring all its keys.
\end{enumerate}
The ancestor invariant follows by induction: a loss that could
introduce an external ancestor discards the affected tree.
The champions form an upper set. A new champion is incomparable
with all earlier ones, since it had no ancestors and no champion
has lost to a nonchampion. For every node in a recorded or active
tree, its subtree size is at most two to the power of its number
of tree children, because each merger at most doubles its size.
Each champion therefore has at least $d$ recorded wins.

While the active mass $W$ (total number of active keys) is at least
$kp$, use the active tree sizes as weights in Lemma~\ref{lem:count}
both for $J=H$ and for $J=\varnothing$. They satisfy the weight
condition by the ancestor invariant. Counting ordered choices gives
\[
 e_q\ge\frac{1}{q!}\prod_{b=0}^{q-1}(W-bp)\ge p^q.
\]
Thus $E(H)\le |H|d+S$ and $E(\varnothing)\le S$.
In addition to the recorded champion wins, each discarded tree
contributes one unit to $E(H)$. Either a champion won, or an active
nonroot lost again after losing to its tree parent. Both that
parent and the loser are permanently retired, so the earlier
loss remains outside $H$. These charges are distinct.
At most $S$ trees of size at most $p/2$ have been discarded.
Consequently $W\ge n-kp-Sp/2\ge(k+1)p$ whenever $W\ge kp$
and $|H|\le k$. Each step decreases $W$ by at most $p$,
so induction maintains $W\ge kp$ through the arrival of champion
$k$. With at least $2k$ active roots a correct leaf is impossible.
Finiteness therefore forces that arrival.

\subsubsection*{Protecting a branch}
Keep $H$ fixed from now on. Call the remaining keys outsiders.
The champion rules continue. Among outsiders make a nonroot of
$P-H$ lose whenever possible. A step is exceptional if it involves
a champion or repeats an outsider's loss to another outsider.
Since $E(H)\le D$ and $kd$ recorded wins have already occurred,
there are at most $S$ exceptional steps from now on.
Every ordinary query compares two roots of $P-H$.

Let $b_y$ count distinct recorded children of champion $y$ that
have lost to an outsider since the arrival of champion $k$.
A branch of $x$ is the recorded subtree at a child of $x$.
It is intact if none of its keys has lost since the tree was recorded.
Write $\lambda=\ceil{\log(2D)}$. Every key in an upper set of size
at most $k$ has at most $D$ wins: extend the set to size $k$ and
apply Lemma~\ref{lem:count}.

\begin{lemma}\label{lem:intact}
If $b_x\le B$, there is an intact branch of $x$ of size at least
$2^{d-L(B)}$, where $L(B)=1+B+2S+\lambda$, provided $d-L(B)\ge1$.
\end{lemma}
\begin{proof}
Before the last champion arrived, new losses inside an already
recorded branch were repeated losses, at most $S$ by
$E(\varnothing)\le S$. Subsequent exceptional steps spoil at most
$S$ more branches. An ordinary loss inside a recorded tree must be
at a direct child, since deeper nodes already have an outsider
ancestor. Remove the at most $B+2S$ spoiled branches.
In chronological order, each skipped merger increases the ratio
of original to retained size by at most two. Each retained merger
adds the same amount to both sizes and cannot increase the ratio.
The retained size exceeds $2^{d-1-B-2S}$. Subtract the root and
choose the largest of at most $D$ children to get the claim.
\end{proof}

\begin{lemma}\label{lem:swap}
Let $x,y$ be distinct champions with $y>x$ not yet implied.
If $x$ has an intact branch of size at least $2^{d-L}$ and
$d-L-k\lambda\ge1$, then $b_y\le S+k(L+k\lambda)$.
\end{lemma}
\begin{proof}
Let $A$ consist of $y$ and all champions known below it. Write
$t=|A|$. The upper set $H\setminus A$ contains $x$. Extend it by
$t$ nodes of the intact branch, starting at its root and descending
to a largest child each time. Each prefix remains upper, since the
branch has acquired no new incoming comparison. A selected node
has at most $D$ children, so a subtree of size $w\ge2$ has a child
subtree of size at least $w/(2D)$. The size hypothesis allows all
$t$ choices, each with at least $d-L-k\lambda$ recorded wins.
For the resulting upper set $J$ of size $k$,
\[
 D\ge E(J)\ge (k-t)d+t(d-L-k\lambda)+b_y .
\]
Indeed, each child counted by $b_y$ lost twice, with at most one
loss deductible. None is a loser in the recorded wins just counted:
the recorded trees are disjoint and $y$ was removed. Rearrangement
proves the bound.
\end{proof}

\begin{proof}[Completion of the proof of Proposition~\ref{prop:budget}]
Split play into intervals separated by exceptional steps. At the
start of an interval, strip off successive unique maxima in $H$
until none remains. This identifies an initial segment fixed in
every extension; the segment can only grow. If the remaining set
is nonempty it has two distinct maximal elements $x,y$.
Suppose $b_z\le B$ on this remaining set, initially with $B=0$.
Choose an intact branch of $x$ by Lemma~\ref{lem:intact} and let
its root win every ordinary contest involving it. Other ordinary
contests may go either way. No proper descendant can be queried
in an ordinary contest, so the branch stays intact.

Put $F(B)=S+k(L(B)+k\lambda)$. The order within $H$ is unchanged
during the interval. Lemma~\ref{lem:swap} bounds every $b_z$ other
than $b_x$ in the remaining set by $F(B)$, since $x$ is maximal.
In particular $y$ now supplies an intact branch by
Lemma~\ref{lem:intact}. Interchanging $y$ and $x$ in
Lemma~\ref{lem:swap} gives $b_x\le F(F(B))$ throughout.
After an exceptional query replace $B$ by $F(F(B))+1$.
There are at most $S$ updates. For fixed $k,S$, all these bounds
are $O_{k,S}(\log d)$, since $F$ is affine with slope $k$ and
intercept $O_{k,S}(\log d)$. Choose $d$ large enough that all
size hypotheses hold and all these bounds are below $d-2S-1$.

At a correct leaf $P-H$ has a unique root. Except for at most
$2S$ spoiled branches and one surviving root, every recorded child
has therefore lost to an outsider during this phase. Thus
$b_z\ge d-2S-1$ for every champion, forcing the stripped segment
to exhaust $H$. But arrival of champion $h$ multiplies the possible
internal orders by $h$, and only champion comparisons reduce their
number, each by at most a factor two. A total order requires at
least $\ceil{\log(k!)}$ such comparisons, including those before
the last arrival. All count in $E(H)$ in addition to the $kd$
recorded wins, contradicting $S<\log(k!)$.
\end{proof}

\subsection{Counterexamples for large rank requirements}\label{sec:largesep}
The lower bound in Proposition~\ref{prop:budget} forces a
separation whenever an initial exact comparison count is small
enough to propagate along the pairing recurrence.

\begin{lemma}\label{lem:transport}
Fix integers $k\ge2$ and $u\ge1$ and put $N_s=k+2^su$ for $s\ge0$.
Suppose there are nonnegative integers $a,S$ satisfying
\[
 C_k(N_0)+ka\le S<\log(k!),\qquad 2^au\ge2k+S/2+1 .
\]
Then for some $s\ge1$ and $j=2^su-1$,
\[
 M_{k,j}(N_s+k)<V_{k+1}(N_s).
\]
\end{lemma}
\begin{proof}
If Yao's equality held for every step, iterating
equation~\eqref{eq:pair-recurrence} would give
$C_k(N_{d+a})\le C_k(N_0)+k(d+a)\le kd+S$ for every $d\ge0$.
By the second hypothesis,
$N_{d+a}\ge(2k+S/2+1)2^d$.
For sufficiently large $d$, Proposition~\ref{prop:budget} then gives
$C_k(N_{d+a})>kd+S$, a contradiction.
\end{proof}

\begin{proof}[Proof of Theorem~\ref{thm:large}]
Write $k=i\ge1024$, $r=\lfloor\log k\rfloor-10$,
$v=\lfloor r/2\rfloor$, $a=5+v$ and $u=\ceil{k/5}$.
Selecting the $(k+1)$-th largest of $k+u$ keys amounts to selecting
the $u$-th smallest. A balanced minimum tournament has height at most
$12+r$. It uses $k+u-1$ comparisons and at most $11+r$ more per
deletion. Consequently $C_k(N_0)+ka\le S$ for
$S=(a+1)k+(u-1)(11+r)$. Since $u-1<k/5$,
\[
 S/k<8.2+v+r/5\le8.2+0.7r<\log k-\log e\le\log(k!)/k .
\]
Also $2^au/k\ge6.4\cdot2^v\ge6.4(1+v)$, whereas
$2+S/(2k)+1/k<6.2+0.7v+1/k$, using $r\le2v+1$.
Lemma~\ref{lem:transport} now gives the first assertion.

For the second, we give an explicit upper bound on the number of
comparisons to track the exponent. The median-of-medians method~\cite{pick} gives
$V_t(n)\le20n$ for every rank. For $n<14$ sort directly. Otherwise
sort $g=\lfloor n/7\rfloor$ groups of seven using at most $14g$
comparisons by binary insertion, recursively select a median of their medians,
and finish the partition with at most $n-4g$ comparisons since
each group already certifies four positions relative to the pivot.
Counting the pivot on either side, at least $4\ceil{g/2}$ keys
can be discarded whichever side is needed. The number of
comparisons in the inductive step is at most $14g+20g+n-4g+20(n-2g)\le20n$, where we used
$n\le7g+6\le10g$ for $g\ge2$.

For $n>2t$, pair the keys and advance any singleton. Recursively
select rank $t$ among the winners. The transcript identifies the
top $t$ winners, and these together with their paired opponents
contain the global top $t$. Resolve the final selection on at most
$2t$ keys. The pairing comparisons sum to at most $n$, and each
level, including the base case, uses at most $40t$ other comparisons.
Thus
\[
 V_t(n)\le n+40t(1+\ceil{\log(n/t)}).
\]
Take $u=\ceil{k^{1+\alpha}}$, $t=k+1$, $a=0$ and $S=C_k(k+u)$.
Then $S\le(40\alpha+o(1))k\log k<\log(k!)$ for sufficiently
large $k$, and $u/(k\log k)\to\infty$.
Lemma~\ref{lem:transport} gives $j\ge2u-1\ge k^{1+\alpha}$.
\end{proof}

\begin{corollary}\label{cor:extra-fraction}
For any fixed $0<\alpha<1/40$ and every sufficiently large integer $i$,
there is a separating instance in Theorem~\ref{thm:large} in which
the fraction of additional keys is at most $i^{-\alpha}$.
\end{corollary}
\begin{proof}
Part~(ii) of Theorem~\ref{thm:large} gives $j\ge i^{1+\alpha}$.
The fraction of additional keys is
$i/(2i+j+1)\le i/j\le i^{-\alpha}$.
\end{proof}

\section{Exact bounds for third- and fourth-largest selection}
The bounds from Section~\ref{sec:two}, combined with the previous
bounds, give the exact comparison counts for third-largest selection
in Theorem~\ref{thm:third}.
For the fourth largest of $27$ keys, a finite decision-tree search
gives an upper bound that matches Kirkpatrick's lower bound.

\subsection{Third-largest selection}\label{sec:third}
\begin{proof}[Proof of Theorem~\ref{thm:third}]
For $n>3$, simulate an optimal algorithm on $n$ keys using $n-1$
real keys and a dummy key known to be the global minimum. Use the
dummy as one of the two keys in the first comparison. Every
comparison involving it can be answered for free, and the third
largest is a real key. Thus $V_3(n-1)\le V_3(n)-1$, so $V_3(n)-n$
is nondecreasing. For an integer $m\ge5$ and $p=2^m$,
Proposition~\ref{prop:upper} therefore gives the upper bound $n+2m+2$
at $n=5p+2,5p+3,5p+4$. The lower bound in
equation~\eqref{eq:third-lower} matches it at all three sizes. In particular $V_3(164)=176$. This proves part~(i).

For part~(ii), let the parameters in Proposition~\ref{prop:lower}
vary with $m$. Set
\[
 u=\frac{m-4\log(m+3)}{3},\quad H=\lceil u\rceil,\quad
 \delta=4096\,2^{-u},\quad L=32\,2^{(m+u)/2}.
\]
For large $m$, $1\le H\le m$ and $0<\delta\le1/16$.
Since $2^{(m-3u)/2}=(m+3)^2$, we have
$\delta p/L=128(m+3)^2$, which establishes equation~\eqref{eq:small}.
Also $(3\delta/4)2^H\ge3072$. For $0\le h\le H$,
\[
 \log(L2^{-h})-\ceil{(m+4-h)/2}
 \ge 5+(u-h)/2-5/2\ge2 .
\]
This proves equation~\eqref{eq:gap}. Since $\delta p=4096p^{2/3}(m+3)^{4/3}$,
Proposition~\ref{prop:lower} gives the lower bound $n+2m+3$ throughout
\[
 (5+\delta)p+2\le n\le8p+1,
\]
where it matches the upper bound in equation~\eqref{eq:third-upper}. This proves part~(ii).
\end{proof}

\begin{corollary}[Kirkpatrick--Aigner formula for almost all input sizes]
\label{cor:third-almost-all}
The upper bound in equation~\eqref{eq:third-upper} is attained for all but
$O(X^{2/3}(\log X)^{4/3})$ integers $3\le n\le X$.
\end{corollary}
\begin{proof}
For each integer $m\ge0$, put $p=2^m$. In the block $4p<n-1\le8p$,
the previous bounds agree through $n=5p+1$. For sufficiently large $m$,
Theorem~\ref{thm:third}(ii) establishes equality in
equation~\eqref{eq:third-upper} from
$n=5p+\ceil{4096p^{2/3}(m+3)^{4/3}}+2$ to $8p+1$.
Thus the block contains $O(2^{2m/3}(m+3)^{4/3})$ exceptions.
Summing this bound over $m\le\log X$ and including the finitely
many small blocks gives the claimed count.
\end{proof}

\subsection{Fourth-largest selection}
\label{subsec:fourth-search}
Small exact instances can be studied by decision-tree search~\cite{sea,cremer}.

\begin{proposition}\label{prop:v4-27}
$V_4(27)=37$.
\end{proposition}
\begin{proof}
Kirkpatrick's lower bound in equation~\eqref{eq:kirk} gives
$28+\lceil\log(25/4)\rceil+\lceil\log(25/5)\rceil+
\lceil\log(25/6)\rceil=37$.
For the upper bound we give a reproducible finite search. It suffices
to find one strategy, so we may restrict which comparisons to try.
A failed search need not imply that the budget is insufficient.

\paragraph{Initial order.}
Run balanced knockout tournaments on four disjoint blocks of sizes
$16,8,2,1$, using $23$ comparisons. Recursively label the winning half
of each match before the losing half. This gives the same labeled order
$P_0$ for every outcome. Explicitly, use labels $0,\ldots,26$ and
block starts $0,16,24,26$, respectively. In a block of size $s$ starting
at $h$, for each $1\le j<s$ put an edge from $h+j-2^{\nu_2(j)}$ to
$h+j$, where $2^{\nu_2(j)}$ is the largest power of two dividing $j$.
Take the transitive closure, with edges directed from larger to smaller.

\paragraph{Reduction.}
A call $\mathcal S(P,k,b)$ asks for the $k$-th largest key in $P$,
with $1\le k\le |P|$ and $b\ge0$ comparisons left. Keep the original labels. Write $U(x)$ and $D(x)$
for the sets of strict ancestors and descendants in the current order, and locally write
$a_x=|U(x)|$, $d_x=|D(x)|$. Recompute these quantities after each change.
Perform the following reduction at the start of every call.
\begin{enumerate}
\item Discard simultaneously all keys with $a_x\ge k$. None can be
among the top $k$.
\item With $n$ the remaining size, if any key has $d_x>n-k$, delete
the least-labeled such key, decrease $k$ by one, and return to step 1.
Otherwise stop.
\end{enumerate}
The second deletion is valid since the latest possible rank of that
key is $n-d_x<k$. Each deletion keeps the induced order, including
all relations previously inferred by transitivity.

\paragraph{Stopping and pruning.}
For an order $Q$ with roots $R$, put
\[
 C_1(Q)=|R|-1,\qquad
 C_2(Q)=|R|-2+\left\lceil\log\sum_{v\in R}2^{|\{z:U_Q(z)=\{v\}\}|}\right\rceil .
\]
These are the exact remaining comparison counts for ranks one and
two, given by a maximum tournament and Lemma~\ref{lem:second},
respectively. The formula for $C_2(Q)$ applies when $Q$ has at least
two keys. For any positive integer $q$, $\lceil\log q\rceil$ is the bit length of $q-1$.
If $k\le2$, return success exactly when $C_k(P)\le b$.
For $k>2$ return failure if $b=0$.

When $k=3$, compute $C_2(P-v)$ for every root $v$, directly on the
induced order. Return failure if any value exceeds $b$. For each value
equal to $b$, exclude all next comparisons involving that root.
Indeed, fixing $v$ as the maximum leaves second-largest selection on
$P-v$, and a comparison involving $v$ has a fixed answer under this
restriction. Thus it would leave only $b-1$ useful comparisons.

\paragraph{Candidate pairs.}
Consider only incomparable pairs $x<y$ in label order, respecting
the exclusions above. The following filters favor pairs with similar
numbers of descendants. They are search heuristics and require no
assumption about the form of an optimal tree.
\begin{enumerate}
\item For $k=4$ and $b\ge11$, use only the unordered pairs of
types $(a_x,d_x)$ and $(a_y,d_y)$ listed below. Either assignment
of the types to the labels is allowed.
\[
\begin{array}{c|lll}
 b & \multicolumn{3}{l}{\text{Permitted pairs of types}}\\ \hline
14 &(0,1),(1,3) \\
13 &(0,4),(1,6) & (1,5),(1,6) \\
12 &(0,7),(0,10)& (0,7),(1,9)& (0,7),(1,10) \\
11 &(0,3),(1,3)& (0,8),(1,6)& (1,1),(1,1)
\end{array}
\]
\item For $k=4$ and $b\le10$, require $a_x+a_y\le2$ and
$|d_x-d_y|\le3$.
\item For $k=3$, require $a_x,a_y\le1$. If $a_x=a_y$, require
$U(x)=U(y)$ and $|d_x-d_y|\le1$. Otherwise require $|d_x-d_y|\le2$.
\end{enumerate}

\paragraph{Recursion.}
Give each surviving pair the score $\min(d_x,d_y)$,
adding two if both keys are roots. Try pairs in decreasing order of
score, breaking ties by increasing lexicographic order of $(x,y)$.
Let $P[x\to y]$ denote the transitive closure after declaring the
key labeled $x$ larger than the key labeled $y$. For each pair proceed as follows.
\begin{enumerate}
\item Call $\mathcal S(P[x\to y],k,b-1)$. If it fails, skip to the next pair.
\item Call $\mathcal S(P[y\to x],k,b-1)$ from the same parent state.
If it succeeds, return success immediately.
\end{enumerate}
Return failure after exhausting the list. Induction on $b$ proves
that success supplies a valid strategy. The reductions preserve the
target, the stopping rules provide strategies within budget, and an
accepted pair covers both possible outcomes with one comparison.

\paragraph{Reproduction checks.}
Starting from $\mathcal S(P_0,4,14)$, depth-first evaluation without
memoization returns success in $85{,}302$ calls. Count each invocation
once on entry, including the initial call and failed trials. Reductions
and evaluations of $C_1,C_2$ do not count as calls.
For a second check, retain only the first successful pair and its two
successful subtrees at each internal node. At each stopping node of
this tree record $37-b+C_k(P)$ after reduction. The resulting counts are
\[
\begin{array}{c|rrr}
\text{Total comparison bound} &35&36&37\\ \hline
\text{Stopping nodes}&6&78&618
\end{array}
\]
Thus the tree has $702$ stopping nodes and $701$ internal nodes
before expanding the rank-one and rank-two strategies.
The initial tournaments and the remaining strategy together use
at most $23+14=37$ comparisons.
\end{proof}

\section{Improved lower bounds for general selection}\label{sec:rank}
Proposition~\ref{prop:budget} supplied the exact-selection lower
bound for the large-rank counterexamples. The same bound narrows the
gap to the Hadian--Sobel upper bound and bounds the extra comparisons
needed to return the selected keys in order.

\begin{proof}[Proof of Theorem~\ref{thm:rank}]
Fix $k\ge2$. We choose the largest integer slack below $\log(k!)$
and then the largest scale permitted by the input size. Since $k$
is fixed, this scale tends to infinity with $n$, as required by
the proposition.
In Proposition~\ref{prop:budget} take $S=\ceil{\log(k!)}-1$ and
$d=\lfloor\log(n/(2k+S/2+1))\rfloor$. Integrality gives
\[
 V_{k+1}(n)\ge n-k-1+kd+\ceil{\log(k!)}.
\]
Now $\log(k!)=k\log k-O(k)$ by integral comparison, and
$\log(2k+S/2+1)\le\log k+\log\log k+O(1)$ with absolute constants.
Substitution proves the claim.
\end{proof}

\begin{corollary}[Gap to the Hadian--Sobel bound]\label{cor:rank-gap}
For every integer $k\ge2$ and all sufficiently large $n$
depending on $k$, the difference between the upper
bound in equation~\eqref{eq:hs} at $t=k+1$ and $V_{k+1}(n)$ is at most
$k\log\log k+O(k)$.
\end{corollary}
\begin{proof}
At $t=k+1$ the right-hand side of equation~\eqref{eq:hs} is at most
$n+k\log n$, since $\ceil{\log(n-k+1)}\le\log n+1$.
Subtract the lower bound of Theorem~\ref{thm:rank}.
\end{proof}

The same lower bound limits the extra comparisons needed to
determine the internal order of the selected keys.

\begin{corollary}[Ordered and unordered selection]\label{cor:ordered}
For integers $1\le t\le n$, let $U_t(n)$ and $W_t(n)$ be the
minimum worst-case numbers of comparisons needed to find the top
$t$ of $n$ keys as a set and in sorted order, respectively, as in
\cite[Sec.~5.3.3]{knuth}. For $t=k+1$ in the range of
Theorem~\ref{thm:rank},
$W_t(n)-U_t(n)=O(k(1+\log\log k))$.
\end{corollary}
\begin{proof}
The minimum of the returned set gives $V_t(n)\le U_t(n)+t-1$.
A balanced knockout tree followed by $t-1$ deletions of the winner
uses at most $n-1+(t-1)(\ceil{\log n}-1)$ comparisons, since the
first opponent advances without a match at each deletion.
Subtract the lower bound for $U_t(n)$.
\end{proof}

\section{Conclusion and Open Problems}
We disproved Frances Yao's conjecture by showing that additional
input keys can reduce the optimal worst-case comparison cost while
the two rank requirements stay fixed. Two extra keys suffice for
infinitely many counterexamples, and separations also occur for
every $i\ge1024$. Then our results are extended to exact selection problems. For exact third-largest selection, we determined
new exact comparison counts and showed that the exceptions to the
Kirkpatrick--Aigner formula have density zero. For the fourth
largest of $27$ keys, a decision-tree search attained
Kirkpatrick's lower bound, establishing $V_4(27)=37$. For general ranks, we improved
the comparison lower bound on sufficiently large inputs.

These results leave open when additional keys save comparisons
and how far the bounds for exact selection can be extended.

\paragraph{Counterexamples to Yao's conjecture.}
Do there exist nonnegative integers $i,j$ for which adding one key
to the minimum input size $i+j+1$ gives
\[
 M_{i,j}(i+j+2)<V_{i+1}(i+j+1)?
\]
For each integer $3\le i<1024$, do there exist a nonnegative
integer $j$ and an input size $n>i+j+1$ for which equation~\eqref{eq:yao} fails?

\paragraph{Third-largest selection.}
For a sufficiently large integer $m$, put $p=2^m$ and consider the block
$4p+2\le n\le8p+1$. Within this block, $V_3(n)-n$ is nondecreasing
and can take only the values $2m+2$ and $2m+3$. At what input size
does it first reach $2m+3$? Table~\ref{tab:bounds} places the
transition between $5p+5$ and $b$, inclusive. Locating it would
determine the exact comparison count throughout the block.

\paragraph{Selection at general ranks.}
For each integer $k\ge2$ and all sufficiently large $n$ in terms of
$k$, the Hadian--Sobel upper bound in equation~\eqref{eq:hs} and the
lower bound in Theorem~\ref{thm:rank} differ by at most
$k\log\log k+O(k)$ (see Corollary~\ref{cor:rank-gap}). In the same
regime, can one obtain upper and lower bounds on $V_{k+1}(n)$ that
differ by $O(k)$ with an absolute implied constant?

\section*{AI Statement}

We used GPT to assist in developing the main proofs and to draft and refine the manuscript. The authors have reviewed and verified all AI-assisted material and take full responsibility for the content of the paper.


\bibliographystyle{plain}
\bibliography{yao-selection}
\end{document}